# Comparing Performance and Stability of Polyaniline-based Composites with $Ti_3C_2T_x$, $MoS_2$ and $WO_3$ for Ammonia Sensing

Oriane de Leuze,[†] Shirin Afyouni,[‡] Joshua Fernandes,[¶] Sophie Hermans,[†] and Benoît Hackens[*,†]

[†]*IMCN, UCLouvain, Louvain-La-Neuve, Belgium*
[‡]*VOCSens, Louvain-La-Neuve, Belgium*
[¶]*Materials Discovery and Interfaces, Ruhr University Bochum, Bochum, Germany*
E-mail: benoit.hackens@uclouvain.be

## Abstract

Room-temperature gas sensing is essential for the development of portable and low-consumption devices. For this, chemiresistive transducers relying on conductive polymers such as polyaniline (PANI) are widely regarded as promising candidates. However, their practical implementation remains hindered by limited reproducibility, poor stability, and aging effects. Moreover, the lack of comparative studies makes it difficult to disentangle intrinsic material properties from synthesis- and processing-induced variability. Here, we provide a comparative study of pristine PANI and composite materials including PANI-$MoS_2$, PANI-$Ti_3C_2T_x$ and PANI-$WO_3$, synthesized and processed through a common protocol, and measured simultaneously, thereby enabling a direct assessment of the impact of each incorporated phase on the sensing performance. All composite materials exhibited improved stability, reproducibility and long-term sensitivity compared to pristine PANI. Among them, PANI-$Ti_3C_2T_x$ provides the best compromise as it combines reduced response dispersion, weaker humidity dependence, fastest kinetics and the smallest loss of sensitivity over time. The comparative approach also reveals specific interaction between the incorporated phase and PANI beyond morphological effects. In particular, the baseline resistance of PANI-$MoS_2$ is orders of magnitude lower than that of the other materials, indicating the presence of a strong electronic interaction between PANI and $MoS_2$. Beyond rigid Si/$SiO_2$-based transducers, all sensing materials were successfully transferred onto paper-based substrates, enabling sub-ppm ammonia detection with PANI-$MoS_2$ and PANI-$Ti_3C_2T_x$ which maintain nearly identical response profiles after two months. Overall, this work highlights composite engineering as an effective strategy to improve reproducibility, stability and resistance to aging, key requirements to develop reliable chemiresistive sensing devices.

# Introduction

Monitoring air composition has become increasingly important in the context of air quality, pollution, and public health.[1,2] A vast number of methods exist to determine the composition of a mixture of gases, ranging from bulk equipment such as gas chromatography and ion mobility spectroscopy, to more portable devices such as sensors. Today, proper environmental monitoring requires information from a broad network of sensors, underlining the need for portable, low consumption sensing devices.[3] Chemiresistors are therefore very attractive for their use as transducer in a sensing device given their possibilities for miniaturization through microfabrication processes.

While literature is rich regarding chemiresistors, most of the sensing results reported are at an early stage, making it difficult to transpose into industrial applications. Sample-to-sample reproducibility, aging and dependence to environmental fluctuations such as humidity or temperature variations are typical challenges encountered when aiming to increase the technological readiness level of a chemiresistor.[4] In parallel, the number of promising sensing materials keeps increasing, expanding design possibilities for chemiresistors.[5]

In this work, we focus on polyaniline, which is a well-known conductive polymer used for $NH_3$ and volatile organic compounds (VOCs) detection at room temperature, similarly to polypyrrole.[6,7] There is a strong interest in the monitoring of ammonia levels due its extensive industrial applications and hazardous effects on health.[8,9] While PANI exhibits impressive sensing performances in terms of limit of detection (LOD), limitations remain regarding environmental stability, selectivity and reproducibility. This is also a common problem for other conductive polymers.[10] To overcome those limitations, PANI is often combined with other sensitive materials such as metals, metal oxides, carbon materials, transition-metal dichalcogenides (TMDs) and metal-organic frameworks to improve its sensitivity, speed, selectivity and stability.[11–13] As an example, PANI was recently combined with $MoSe_2$ and $Ti_3C_2T_x$ and showed enhanced response amplitude, sensing kinetics, selectivity and stability.[14]

In the majority of studies reporting synergistic effects between PANI and other sensing materials, composites are investigated individually, making it challenging to disentangle the contribution of the incorporated phase from that of the synthesis protocol.[15] Reported performance enhancement are then difficult to ascribe only to intrinsic materials properties. Comparative investigations relying on the same synthesis protocol, deposition techniques and sensing measurements remain scarce, but are essential to reach scientific conclusions on which practical applications can be built. In this work, the sensing performance of PANI, PANI-$MoS_2$, PANI-$Ti_3C_2T_x$ and PANI-$WO_3$ synthesized by the same chemical route is examined in the framework of ammonia detection, as those specific composites recently drew a specific interest for their sensing performance enhancement compared to pristine PANI.[16–18] Among the selected materials, $MoS_2$ is a semiconducting TMD of interest for tunable heterojunction formation when combined with other sensitive materials,[19] $Ti_3C_2T_x$ is a metallic MXene with high conductivity and rich surface chemistry, as $T_x$ represents the functional groups, often -O, -OH and -F,[20] while $WO_3$ is a semiconducting metal oxide well-known for gas sensing applications.[21] These materials are selected because they have very distinct electronic structures, surface properties and morphologies, providing a relevant framework to examine composite effects in PANI-based sensing materials.

In this study, the sensing performance of pristine PANI and PANI-$MoS_2$, PANI-$Ti_3C_2T_x$ and PANI-$WO_3$ is comparatively evaluated in terms of response amplitude, response time, response versus concentration characteristics and response reproducibility. The testing conditions are subsequently varied in humidity and temperature to assess the stability of the sensing materials under different environmental conditions. In addition, the evolution of baseline resistance and response amplitude over time is investigated for each material to evaluate aging effects. Lastly, considering the growing interest in flexible devices and green alternatives, the sensing performance and long-term stability of PANI, PANI-$MoS_2$, PANI-$Ti_3C_2T_x$ and PANI-$WO_3$ are further examined on paper substrates as an alternative to rigid Si/$SiO_2$ dies.

## Results and discussion

Here, a chemical polymerization protocol is used to prepare PANI, PANI-$MoS_2$, PANI-$Ti_3C_2T_x$ and PANI-$WO_3$, based on the work of Tian *et al.*[12] $MoS_2$, $Ti_3C_2T_x$ and $WO_3$ are prepared separately and incorporated into the synthesis process before the chemical polymerization step, ensuring strong interaction with PANI. After deposition on Si/$SiO_2$ substrates by dropcasting, the morphology of the dried products is examined by scanning electron microscopy (SEM), shown in Figure 1. The typical nanotube structure of PANI is observed in Figure 1 (a-b), indicating successful polymerization. Next, the close interaction between PANI nanotubes and the added materials in the composite materials reported in Figure 1 (c-h) suggests that the presence of an added material during the polymerization provides nucleation sites for the growth of PANI. Further structural characterizations of $Ti_3C_2T_x$, $MoS_2$ and the PANI-based composites are shown in the Supporting Information, Section S1.

PANI, PANI-$MoS_2$, PANI-$Ti_3C_2T_x$ and PANI-$WO_3$ are deposited on metallic interdigitated electrodes (IDEs) on a silicon substrate and packaged on a DIL16 socket before measurements. Each pair of IDEs covered by a sensing material is here referred to as a sensing pixel. The electrical resistance of the sensing layer is measured under exposure to various ammonia levels ranging from 10 to 70 ppm, as shown in Figure 2 (a-c). The 25-$\mu$m-gap IDEs configuration depicted in Figure S7 is used for all the samples presented in Figure 2. For each sensing material, an increase of resistance under ammonia exposure is observed, followed by a complete recovery to the initial baseline after each pulse. Figure 2 also reports the baseline resistance of several sensing pixels in (d), revealing that PANI, PANI-$Ti_3C_2T_x$ and PANI-$WO_3$ exhibit a similar resistance range above 10 k$\Omega$, whereas PANI-$MoS_2$ pixels are measured in the ~ k$\Omega$ range. This observation is particularly important, as the intrinsic resistivities of pristine PANI and pristine $MoS_2$ are significantly higher than those measured for the composite, indicating a specific electronic interaction between PANI and $MoS_2$, as discussed by Wang *et al.*[22]

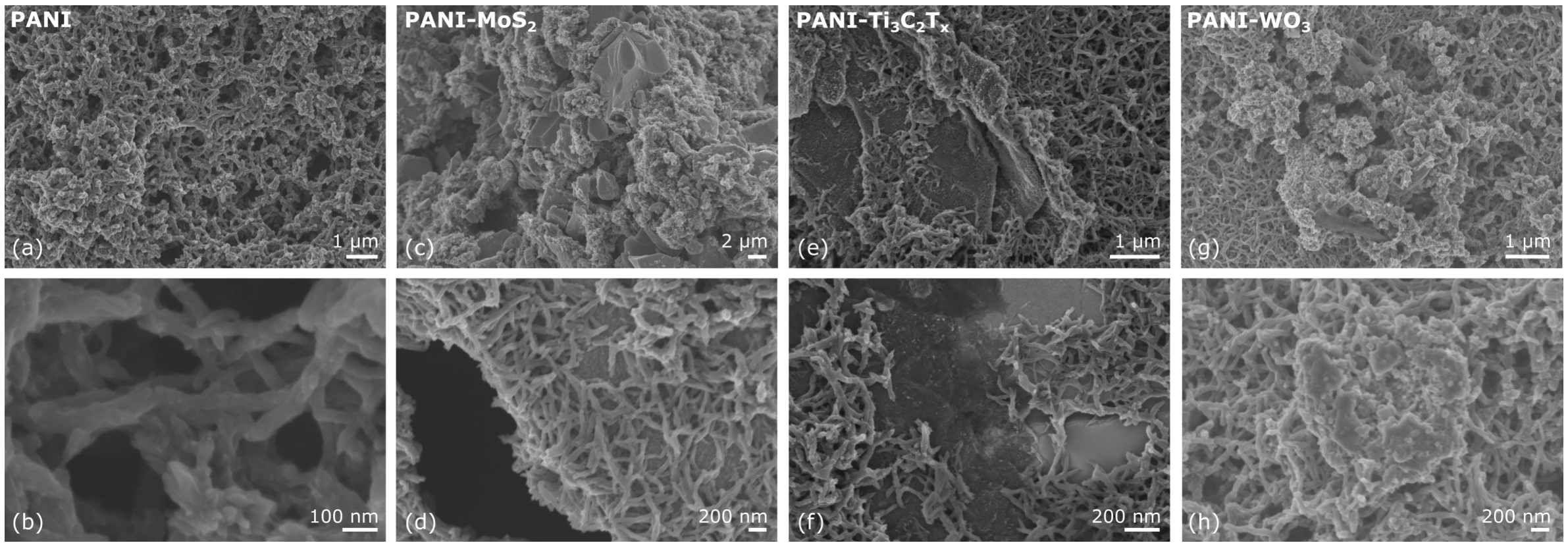

Figure 1: **Morphology of PANI and composites.** SEM micrographs of PANI (a-b), PANI-$MoS_2$ (c-d), PANI-$Ti_3C_2T_x$ (e-f) and PANI-$WO_3$ (g-h), after deposition on a Si/$SiO_2$ substrate, at lower (top) and higher (bottom) magnifications.

From the sensing measurements, the response-concentration curves of the PANI-based materials are extracted and presented in Figure 3 (a), showing similar profiles for all samples. The response is defined as $Resp = \frac{R_g - R_0}{R_0}$, where $R_g$ is the measured resistance and $R_0$ the baseline resistance before gas exposure. Although pristine PANI exhibits a higher response amplitude than the composite materials, it also shows substantially larger pixel-to-pixel variation, as reflected by the error bars in Figure 3 (a). A direct comparison is brought by plotting the standard deviation normalized by the response amplitude for each material as a function of gas exposure, as depicted in Figure 3 (b). Here, the normalized standard deviations of the composite materials are significantly lower than the one of pristine PANI, as per the logarithmic scale. It is also worth noting that the response amplitude of composite materials can be increased by optimizing their weight ratio, as demonstrated in literature for the materials considered here.[14,16,17,23]

A possible explanation for the improvement of response reproducibility with composite materials is related to the nanostructure of the sensing layer: the addition of a material in the solution before the polymerization step creates nucleation sites for the growth of PANI, inducing a more homogeneous structure than the one of PANI alone, as highlighted by the SEM images of the sensing materials presented in Figure 1. A more homogeneous structure induces therefore less sample-to-sample variation in the sensing response. Moreover, the normalized standard deviation of PANI-$Ti_3C_2T_x$ is specifically lower than all the other materials, indicating that a specific enhancement of the response reproducibility takes place. It could be related to the flat, 2D flakes which may favor more even nucleation of PANI compared to the other composites, and by the strong interaction between the rich surface chemistry of MXenes with PANI.[14,24,25] Also, it is worth noting that the baseline resistance of PANI-$Ti_3C_2T_x$ exhibits similar pixel-to-pixel variation as PANI and PANI-$WO_3$, as shown in Figure 2 (d), while having a highly reproducible response amplitude. This feature is very desirable when considering the development of a sensing device that ought to deliver precise concentration readings.

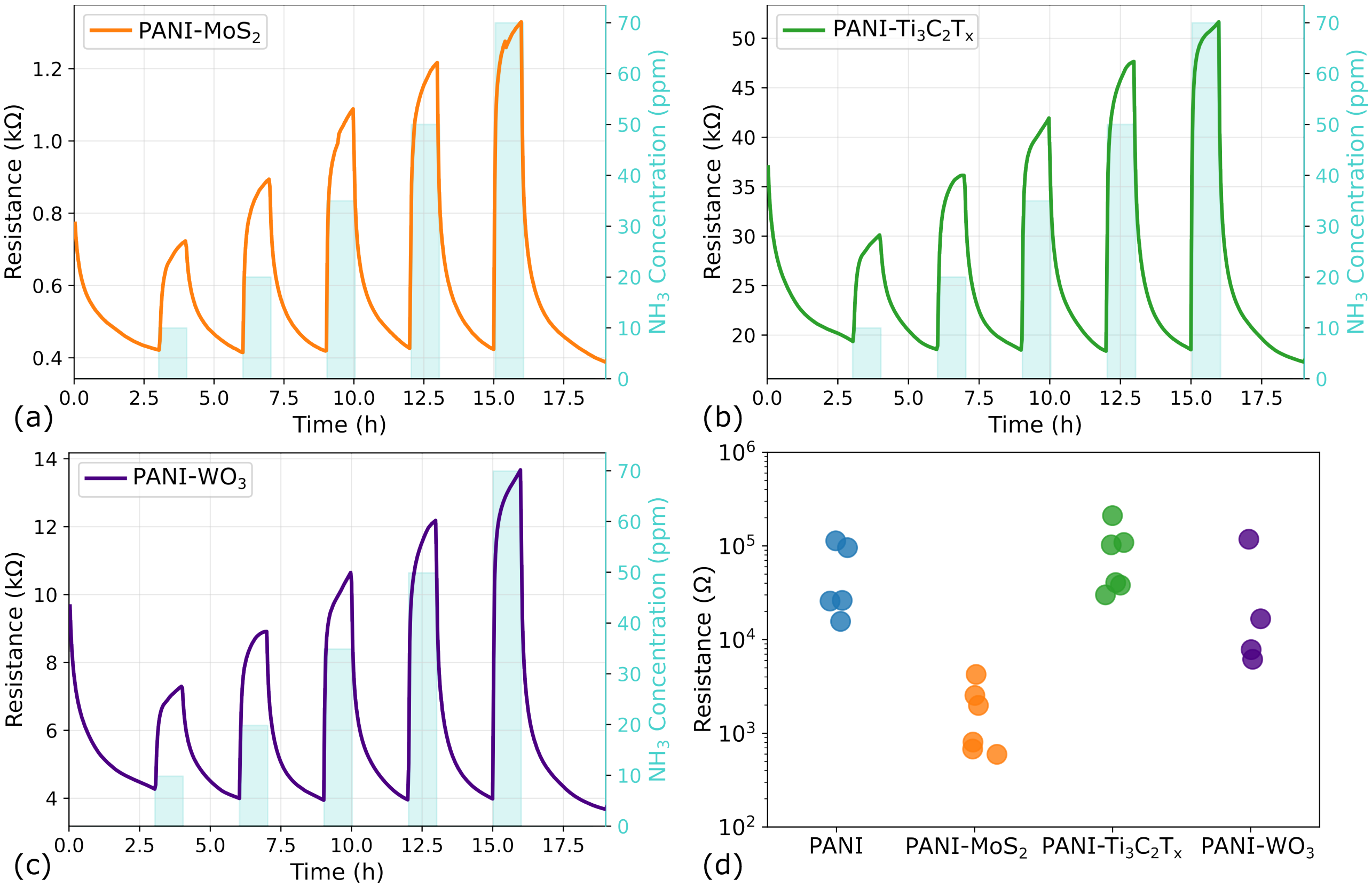

Figure 2: **PANI-based sensing materials under $NH_3$ exposure.** Resistance variation of (a) PANI-$MoS_2$, (b) PANI-$Ti_3C_2T_x$ and (c) PANI-$WO_3$ under $NH_3$ exposure in synthetic air, at 50 % RH and at room temperature. (d) Baseline resistance of PANI-based materials on IDEs, measured simultaneously at 50 % RH and at room temperature. Note that the y-axis is in logarithmic scale for better visualization, and that the resistance decrease observed during the first hours corresponds to the stabilization of the samples.

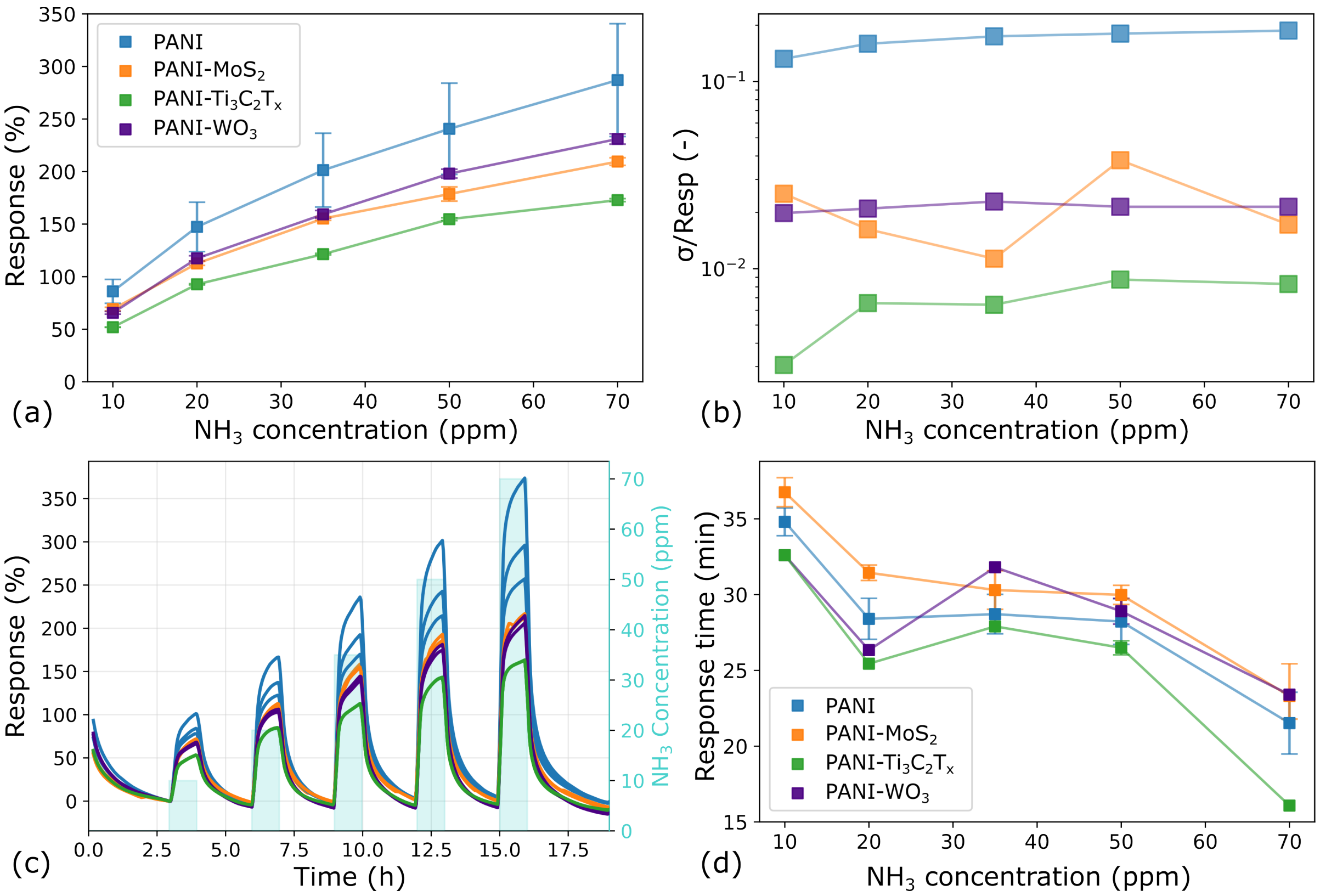

Figure 3: **Response of PANI-based materials: a comparison.** (a) Response of PANI, PANI-$MoS_2$, PANI-$Ti_3C_2T_x$ and PANI-$WO_3$ versus $NH_3$ concentration between 10 and 70 ppm, obtained simultaneously at 50 % RH and at room temperature. The error bars account for pixel-to-pixel variation. (b) Standard deviation $\sigma$ normalized by the response amplitude of PANI-based sensing materials, as a function of gas concentration between 10 and 70 ppm. Note that the y-axis is in logarithmic scale for better visualization. (c) Response profile of PANI, PANI-$MoS_2$, PANI-$Ti_3C_2T_x$ and PANI-$WO_3$ over time, for three sensing pixels for each material obtained simultaneously in the conditions described in (a). (d) Response time of PANI, PANI-$MoS_2$, PANI-$Ti_3C_2T_x$ and PANI-$WO_3$ versus $NH_3$ concentration between 10 and 70 ppm, extracted from (c). The response time is here defined as the time to reach 90% of its maximal value during exposure.

Turning to the sensing dynamics, relatively similar response profiles are observed across all materials. The response time, defined as the time required to reach 90% of the maximal response amplitude, is recorded between 16 and 35 minutes for three samples of each material exposed to $NH_3$ concentrations between 10 and 70 ppm, as depicted in Figure 3 (d). For all tested concentrations, PANI-$Ti_3C_2T_x$ exhibits shorter response time than pristine PANI and the other composite materials, whereas PANI-$MoS_2$ generally displays the slowest response. A similar trend is observed for recovery times, which varies between 45 and 85 minutes, with PANI-$Ti_3C_2T_x$ again showing faster recovery than PANI and the other composites. It is worth noting that the response and recovery times depend on the pulse duration and that caution is required when comparing those characteristic times between different works, as it is also setup-dependent and gas-flow dependent.[26]

## Humidity dependence

Next, we study the effect of humidity on both the baseline resistance and the sensing performance of each material. PANI and PANI-$MoS_2$ show a similar humidity dependence of their baseline, where it first decreases up to 50 % RH and increases at higher humidity, as depicted in Figure 4 (c), whereas PANI-$Ti_3C_2T_x$ and PANI-$WO_3$ baseline resistances decrease as the relative humidity increases between 0 and 70 %. The decrease of resistance as humidity increases can be explained by the $H_2O$ adsorption on the sensing material, where the $H_2O$ itself and $H_3O^+$ ions generated by its ionization have a re-doping effect on PANI, decreasing the resistance of the sensing layer.[12] This re-doping mechanism can cause an over-doping of PANI at high humidity level (> 50 % RH), destroying the conjugated structure and increasing the resistance again, combined with polymer swelling.[27–29] The baseline resistance dependence on humidity of PANI-$Ti_3C_2T_x$ and PANI-$WO_3$ suggests that $Ti_3C_2T_x$ and $WO_3$ are also participating in charge redistribution, mitigating the over-doping of PANI at high humidity, as they show continuous resistance decrease with RH.[14]

The responses to 10 ppm $NH_3$ at 0 % and 70 % humidity of PANI-based materials are depicted in Figures 4 (a) and (b), where the influence of humidity on the sensing kinetics is directly observable. In dry air, the responses do not reach saturation and exhibit incomplete recovery for all the materials, while a stable plateau is reached at 70 % RH, followed by a quasi-complete recovery. Also, the response amplitude of all materials is significantly higher at high humidity levels, reaching values above 250 % for PANI and PANI-$WO_3$, as shown in Figure 4 (d). Such an enhancement of the response amplitude can be explained by the re-doping effect induced by water molecules which increases the number of positively charged nitrogen-containing groups in PANI, increasing the number of adsorption sites for $NH_3$. This increase in the number of adsorption sites combined with the formation of $H_3O^+$ at higher humidity explains the improved sensing performances at high RH.[27]

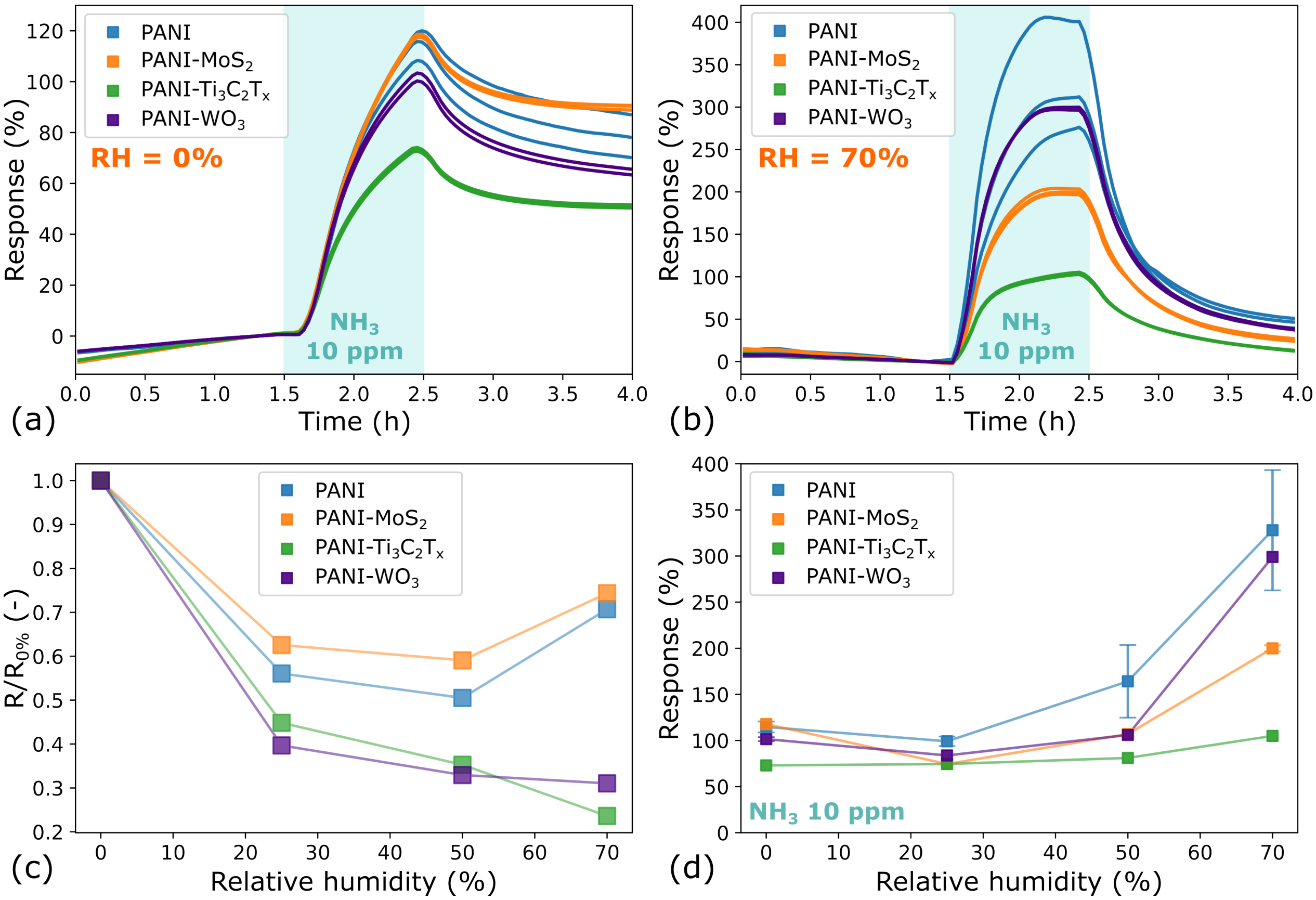

Figure 4: **Effect of humidity on $NH_3$ sensing with PANI-based materials.** (a), (b), Response of PANI, PANI-$MoS_2$, PANI-$Ti_3C_2T_x$ and PANI-$WO_3$ to 10 ppm $NH_3$ at 0 and 70 % RH at room temperature, respectively. The response of three sensing pixels for each material measured simultaneously is depicted. (c) Baseline resistance variation ($R/R_{0\%}$) of the PANI-based materials as a function of humidity at room temperature, where $R_{0\%}$ is defined as the resistance measured at 0 % RH. (d) Response of PANI-based materials to 10 ppm $NH_3$ as a function of humidity, at room temperature.

Several additional interesting points can be raised here. First, the standard deviation of the response is reduced for composite materials compared to the one of pristine PANI, which is consistent with the measurements presented in Figures 3 and 4 (a-b), therefore extending this finding to different humidity levels. Second, the dependence of the response amplitude on humidity is relatively limited for PANI-$Ti_3C_2T_3$ pixels compared to the other sensing materials studied here, despite the differences in sensing kinetics observed in Figures 4 (a-b). This could be attributed to the hydrophilicity of $Ti_3C_2T_x$ on the sensing layer, mitigating humidity-related interferences.[14,30] Lastly, the response amplitude of PANI-$MoS_2$ in dry air is comparable to that of PANI. Decoupling the response to the target gas from environmental fluctuations is a crucial feature in sensor design, and the composite materials presented here offer greater opportunities to achieve such control than pristine PANI alone. Additional temperature-dependent measurements are provided in the supplementary information Section S2, highlighting the specific interaction between PANI and $MoS_2$.

## Aging

Beyond their sensing characteristics, the aging behavior of PANI-based materials is also evaluated, as it is a defining feature for device development that is often overlooked in the literature. The samples were measured over one month with the same conditions - 50 % RH and room temperature - and stored under ambient conditions in the lab. The evolution of baseline resistance and sensing response of all samples is presented in Figures 5 (a) and (b). Among the tested materials, the baseline of PANI remains the closest to its initial value after one month, whereas the baseline resistance of the composite materials is between 1.25 and 2 times higher than their initial value. Interestingly, while the baseline of all PANI-based materials is increased during the first ~15 days, its value decreases thereafter, suggesting that the tendency does not simply correspond to a resistance increase that would make the sensor not measurable after a few months, but rather results from concurrent processes.

Regarding the response amplitude to 10 ppm ammonia, Figure 5 (b) shows that the response tends to decrease over time for all the materials. This deterioration is however more pronounced for pristine PANI than for composite materials. In particular, the response amplitude of PANI-$Ti_3C_2T_x$ is best preserved over time. This further emphasizes the overall stability of PANI-$Ti_3C_2T_x$, which also showed the lowest response variability and the lowest dependence of response amplitude on humidity variations. Also, a partial recovery of response amplitude is observed after ~ 15 days for both PANI-$Ti_3C_2T_x$ and PANI-$MoS_2$, highlighting their promise for long-term operation. Further work should aim to decouple the contributions of storage time, sample biasing time and cumulative ammonia exposure on the aging behavior of these sensing materials.

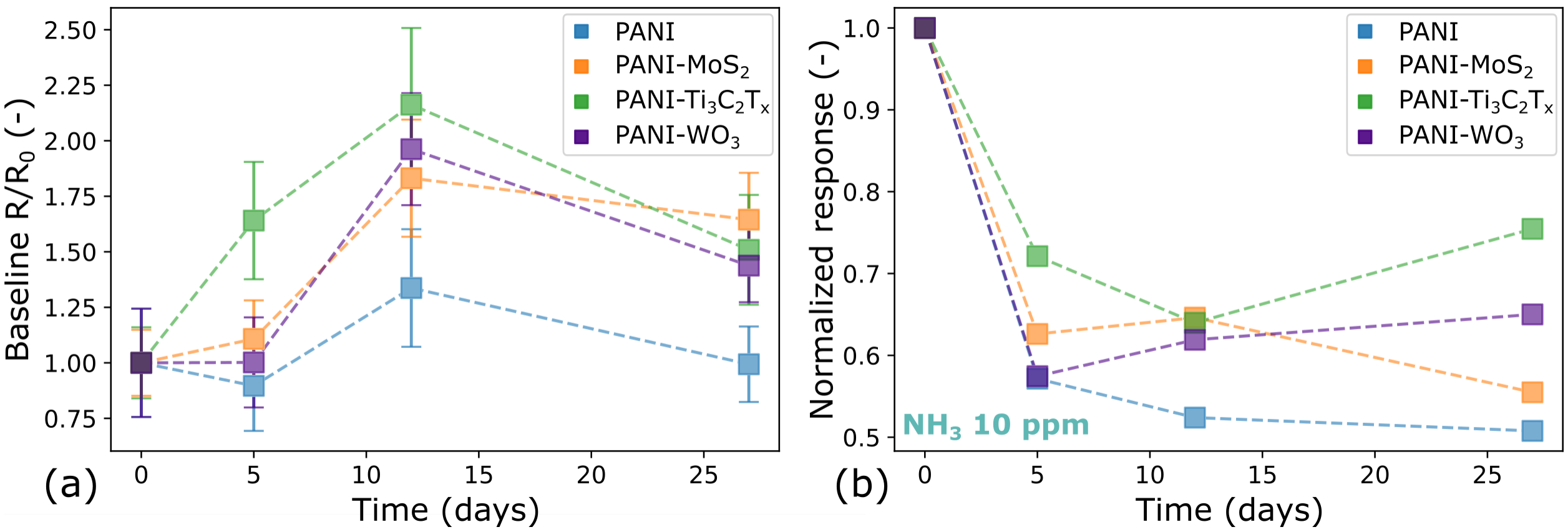

Figure 5: **Aging of PANI-based materials: baseline and sensing performance.** (a) Normalized baseline resistance ($R/R_0$) of PANI, PANI-$MoS_2$, PANI-$Ti_3C_2T_x$ and PANI-$WO_3$ over time at room temperature and 50 % RH, where $R_0$ is the baseline resistance taken at t = 0. (b) Evolution of the normalized response of PANI-based materials to 10 ppm $NH_3$ over time, in ambient conditions. The responses are normalized by their initial value at t = 0. The samples were stored at ambient conditions. Note that time t = 0 represents the first time that the chemiresistor is exposed to $NH_3$.

## PANI-based composites on paper substrates

Beyond conventional rigid silicon chips, there is growing interest in flexible and paper-based sensor platforms for low-cost and sustainable electronics.[31–34] In this context, the performance of the PANI-based composites is also examined on paper substrates consisting of a 2-3 µm pore-size filter equipped with copper foil electrodes, as detailed in Figure S5. Successful sub-ppm $NH_3$ detection is achieved for all materials, with typical response profiles depicted in Figure 6. In particular, the measurements presented in Figure 6 (d) indicate a limit of detection inferior to 350 ppb for three PANI-$WO_3$ samples. Due to the fabrication differences, a larger quantity of sensing material is deposited on paper substrates than on silicon substrates, yielding a higher response amplitude for paper-based transducers, with slower response kinetics. The response profile can be described by the Langmuir–Hinshelwood mechanism,[35]as depicted in Figure S8. Overall, these results demonstrate the versatility of the sensing materials investigated here and suggest that by adapting the design in terms of material loading and active surface area, the sensing capabilities obtained on silicon substrates above can be matched or exceeded using paper substrates. Also, it is worth noting that the baseline resistance of PANI-$MoS_2$ is orders of magnitude lower than other PANI-based materials, consistent with the observations on Si/$SiO_2$ pixels.

Another important aspect when assessing paper substrates as a potential alternative to Si/$SiO_2$ dies is their long-term stability. To investigate this point, the response of the paper sensors to 5 ppm ammonia has been recorded over two months, as shown in Figure S6. In addition to a reduced response amplitude, pristine PANI exhibits a significantly noisier signal and slower kinetics after aging compared with its initial response. PANI-$WO_3$ shows a similar but less pronounced degradation after two months. In contrast, the responses of PANI-$MoS_2$ and PANI-$Ti_3C_2T_x$ to 5 ppm $NH_3$ remain nearly identical to their initial response. This strong retention of sensing performance is a particularly encouraging feature for further applications of PANI-2D composites on paper-based substrates.

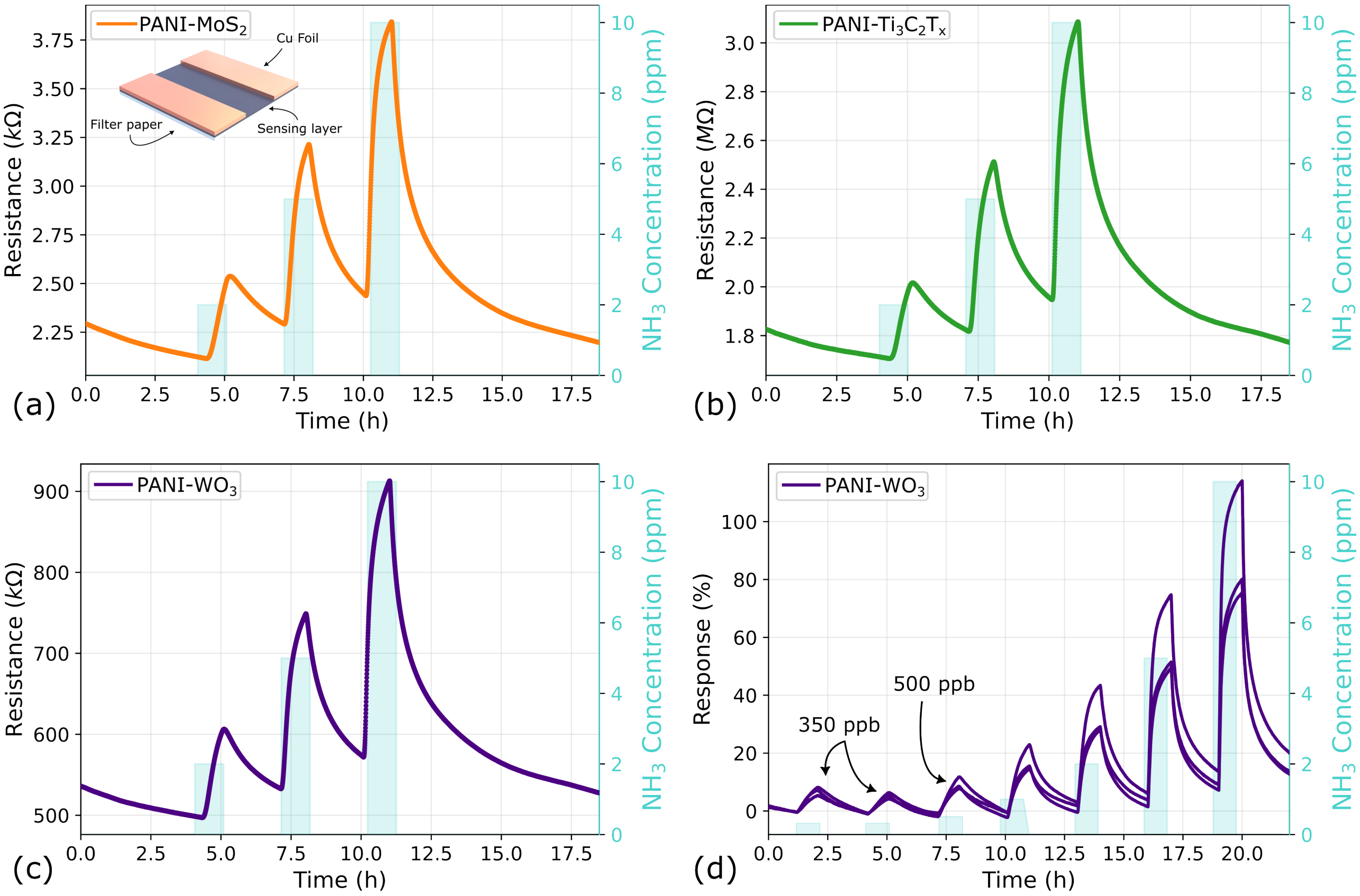

Figure 6: **Response of paper sensors to $NH_3$.** Resistance variation of (a) PANI-$MoS_2$, (b) PANI-$Ti_3C_2T_x$ and (c) PANI-$WO_3$ under exposure to $NH_3$ with a concentration of 2, 5, and 10 ppm, at room temperature and 50 % RH. (d) Response of several PANI-$WO_3$ paper sensors under exposure to low $NH_3$ concentrations, ranging from 350 ppb to 10 ppm.

## Conclusions and perspectives

In this work, we provide a comparative assessment of PANI-based composite chemiresistors for ammonia sensing by examining pristine PANI, PANI-$MoS_2$, PANI-$Ti_3C_2T_x$ and PANI-$WO_3$ prepared, processed and measured with common experimental procedures, yielding results depending only on intrinsic materials properties. Here, composite materials have consistently improved the reproducibility of the response amplitude compared with pristine PANI, and shown an improved robustness against humidity fluctuations and aging. In particular, PANI-$Ti_3C_2T_x$ combines reduced response dispersion, weaker dependence of response amplitude on humidity, faster dynamics and the best preservation of sensing performance over time. These improvements are likely enabled by the role of the added material as nucleation sites during polymerization, yielding a more homogeneous structure and more reproducible transport pathways, while the flake-like morphology and rich surface chemistry of $Ti_3C_2T_x$ could further promote stronger interactions with PANI. These results demonstrate that composite engineering offers an efficient route to stabilize conductive-polymer-based sensing layers to get closer to realistic operating conditions.

The approach used here also highlights that each composite induces distinct electrical and sensing behavior, as for example the low baseline resistance of PANI-$MoS_2$ and its high response amplitude in dry conditions, while PANI-$Ti_3C_2T_x$ displays markedly im-proved stability characteristics. Such observations indicate that charge transfer, doping effects and band alignment between both materials play a crucial role in the sensing performance of these composites. A fine understanding of these mechanisms is required through advanced chemical and electrical characterizations when aiming to increase the technological readiness level of such transducers.

Lastly, pristine PANI, PANI-$MoS_2$, PANI-$Ti_3C_2T_x$ and PANI-$WO_3$ were transferred on paper-based substrates, demonstrating their versatility and compatibility with low-cost and potentially sustainable sensing platforms. Sub-ppm detection of ammonia could be achieved with these devices, and an aging study further highlighted the enhancement brought by the composites, as the response of PANI-$MoS_2$ and PANI-$Ti_3C_2T_x$ were nearly identical to their initial response after two months. Overall, this study highlights the engineering possibilities of composite sensing materials in terms of response reproducibility, stability over time and environmental fluctuations, which are crucial features in sensor development.

# Methods

## Material synthesis

### *$Ti_3C_2T_x$*

In this work, $Ti_3C_2T_x$ is synthesized using the MILD method from its $Ti_3AlC_2$ MAX precursor.[36] A commercial $Ti_3AlC_2$ powder is used here, from Carbon-Ukraine. First, 1.6 g of LiF salt (Sigma-Aldrich, 99%) was dissolved in 20 ml HCl 9M (Sigma-Aldrich, 37%) and stirred in a Teflon beaker at room temperature for 10 min to obtain *in situ* HF. Then, 1 g $Ti_3AlC_2$ is gradually added to the solution over the course of 10 minutes. The etching solution is then heated to 40 °C in an oil bath under constant stirring for 24 h, during which the Teflon beaker is covered by a lid. After etching, the dispersion is washed multiple times with DI water by centrifugation and vortex mixing. Centrifugation cycles were carried out at 6000 rpm for 5 min and repeated until the pH of the supernatant approached 7. A black supernatant is observed after seven washing cycles, indicating the start of the delamination. When delamination starts, the supernatant is collected for 3 cycles or more, then vacuum filtered with a 0.22 µm membrane filter. The filter is left to dry at room temperature overnight and separated from the membrane filter afterward, yielding a free-standing film.

### *$MoS_2$*

The synthesis of pristine $MoS_2$ particles followed the hydrothermal route reported by Hingangavkar and coworkers.[37] Herein, 1.69 g sodium molybdate is added to 100 ml DI water and stirred for 15 minutes. 3.16 g of thioacetamide are then added to the solution and stirred for an additional 15 minutes. Following this, 3M HCl is added dropwise until the pH of the solution reaches 1. The solution is then transferred to a Teflon container placed in a stainless-steel autoclave and heated to 120 $^\circ$C for 4 hours under constant stirring. The obtained $MoS_2$ is then washed several times with DI water by centrifugation and dried overnight at room temperature.

#### *PANI-based composites*

The synthesis method used here is inspired by previous literature reports using a chemical route for PANI synthesis, in the framework of gas sensing.[12,14] In a typical process to synthesize pristine PANI, a first solution (A) is prepared by incorporating 0.114 g ammonium persulfate to 15 ml HCl 1M under stirring. In the meantime, a second solution is added to the sediments of each tube, and the obtained ink is stored at 4 $^\circ$C.

The synthesis protocol used to obtain PANI-based composite materials is exactly the same as described above, with the addition of the second material in solution (A) after incorporating the ammonium persulfate. The remaining steps of the synthesis are carried out exactly as described above. For the synthesis of PANI-$MoS_2$, 139 mg of the $MoS_2$ powder obtained from the synthesis described above is added to solution (A). PANI-$Ti_3C_2T_x$ is obtained using 6.95 mg of a dry film obtained after the MILD method described above. Finally, PANI-$WO_3$ is obtained by adding 46 mg of a commercial $WO_3$ powder from Nano-Hybrids to solution (A). Note that depending on the nature of the added material, the color of the solution obtained after adding (A) to (B) can vary between dark green and dark blue.

### Material deposition

The IDEs are fabricated on 3-inch Si wafers using photolithography followed by evaporation of 20 nm Ti and 200 nm Au. After dicing, the sensing materials are deposited on the IDEs using a SBP 100G series automatic syringe. For paper substrates, a 2-3 $\mu$m pore-size VWR paper filter is used. 40 $\mu$l of the sensing material suspension is deposited on the paper filter using an Eppendorf pipette, after which Cu foil is fixed on the paper substrate, yielding electrodes compatible with pogo pin connectors.

### Gas sensing measurements

Gas sensing measurements are carried out using a constant flux of 500 mL/min, going through a gas chamber fixed on the measuring PCB, as illustrated in Figure S9. Humidity is generated via a bubbler and measured using a Winsen reference sensor. Data acquisition is done using a Keysight DAQ970A, and temperature control is obtained with an Espec SH-242 climatic chamber.

## Supporting Information

The Supporting Information is available free of charge and presents: Structural characterization (XRD, Raman, XPS) of $MoS_2$, $Ti_3C_2T_x$ and composites; Temperature dependence of sensing characteristics, IDE layout; gas-sensing setup.

## Data availability

The data that support the findings of the current study are available from the corresponding author upon request.

## Author Contributions

**Oriane de Leuze:** Writing – original draft, Writing - review and editing, Formal analysis, Data curation, and Conceptualization. **Shirin Afyouni:** Formal analysis, Investigation. **Joshua Fernandes:** Investigation. **Sophie Hermans:** Writing - review and editing, supervision, and Conceptualization. **Benoît Hackens:** Writing – original draft, Writing - review and editing, supervision and Conceptualization.

All authors have given approval to the final version of the manuscript.

## Conflict of interest

There are no conflicts of interest.

## Acknowledgement

B.H. (senior research associate) is supported by the F.R.S.-FNRS. The authors are grateful to the Walloon region for funding this research through the SIAHNA project. The authors also acknowledge financial support from the ARC project DREAMS (21/26.116) and from the FNRS Research Credit (CDR) “CANOE.” The authors also thank Benoît Hubert for his support with the gas bench setup, and VOCSens team and particularly Antoine Enel and Gael Hamoir for technical support and scientific discussions. The author also thank Jean-François Statsyns and Miloud Zitout for technical support.

# Comparing performance and stability of PANI-based composites with $Ti_3C_2T_x$, $MoS_2$ and $WO_3$ for ammonia sensing

Oriane de Leuze,[†] Shirin Afyouni,[‡] Joshua Fernandes,[¶] Sophie Hermans,[†] and Benoît Hackens*,[†]

*[†]IMCN, UCLouvain, Louvain-La-Neuve, Belgium*
*[‡]VOCSens, Louvain-La-Neuve, Belgium*
*[¶]Materials Discovery and Interfaces, Ruhr University Bochum, Germany*

## Supplementary Information

## S1 Material characterization

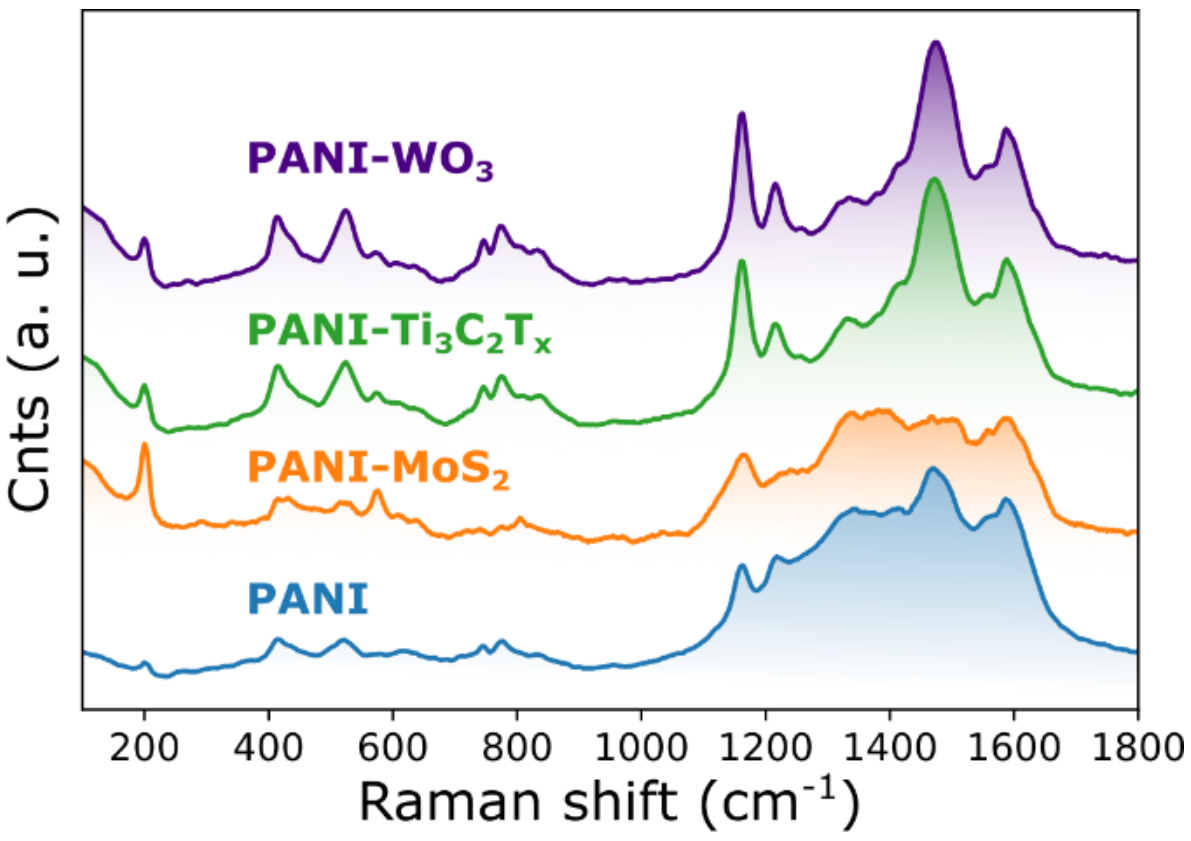

***Figure S1: Raman spectra of PANI and composites.*** *Raman spectra of PANI, PANI-$MoS_2$, PANI-$Ti_3C_2T_x$ and PANI-$WO_3$, obtained with $\lambda = 633$ nm.*

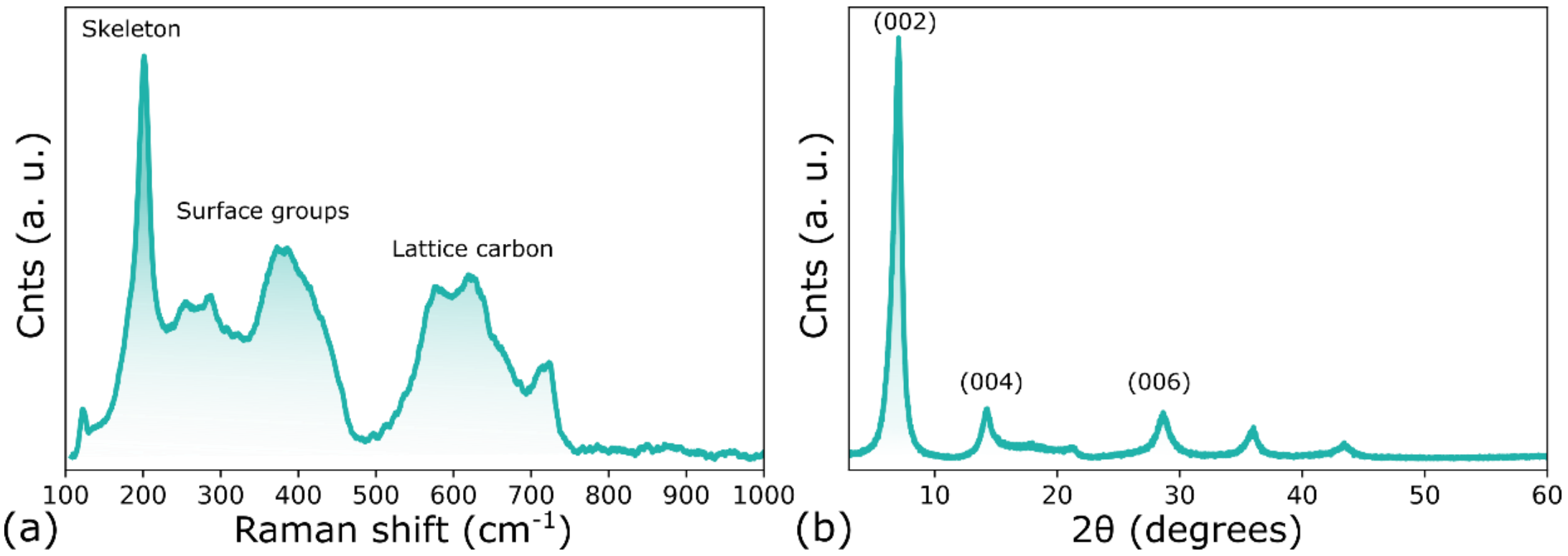

***Figure S2: Structural characterization of $Ti_3C_2T_x$.*** *(a) Raman spectrum of a $Ti_3C_2T_x$ film, obtained with a red ($\lambda = 633$ $cm^{-1}$) laser on a LabRAM Horiba system. (b) XRD diffractogram of a $Ti_3C_2T_x$ film, obtained with a D8 Advance diffractometer (Bruker), equipped with a Cu–Kα (1.5409 A) anode and a LynxEye detector. The filtered film is extracted using the sediment after the start of the delamination.*

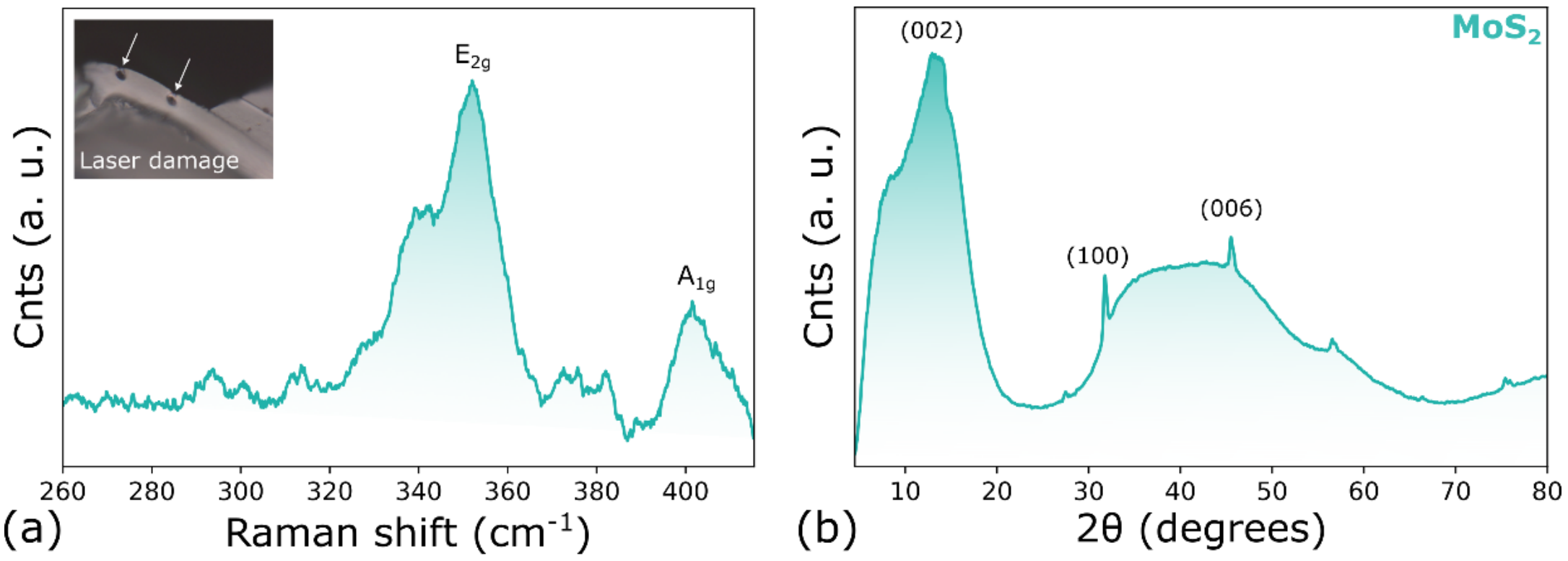

***Figure S3: Structural characterization of MoS2.*** *(a) Raman spectrum of $MoS_2$, acquired with $\lambda$ = 633 nm. The inset shows laser damage observed after spectra acquisition. (b) XRD diffractogram of $MoS_2$.*

## S2 Sensing characteristics: temperature dependence

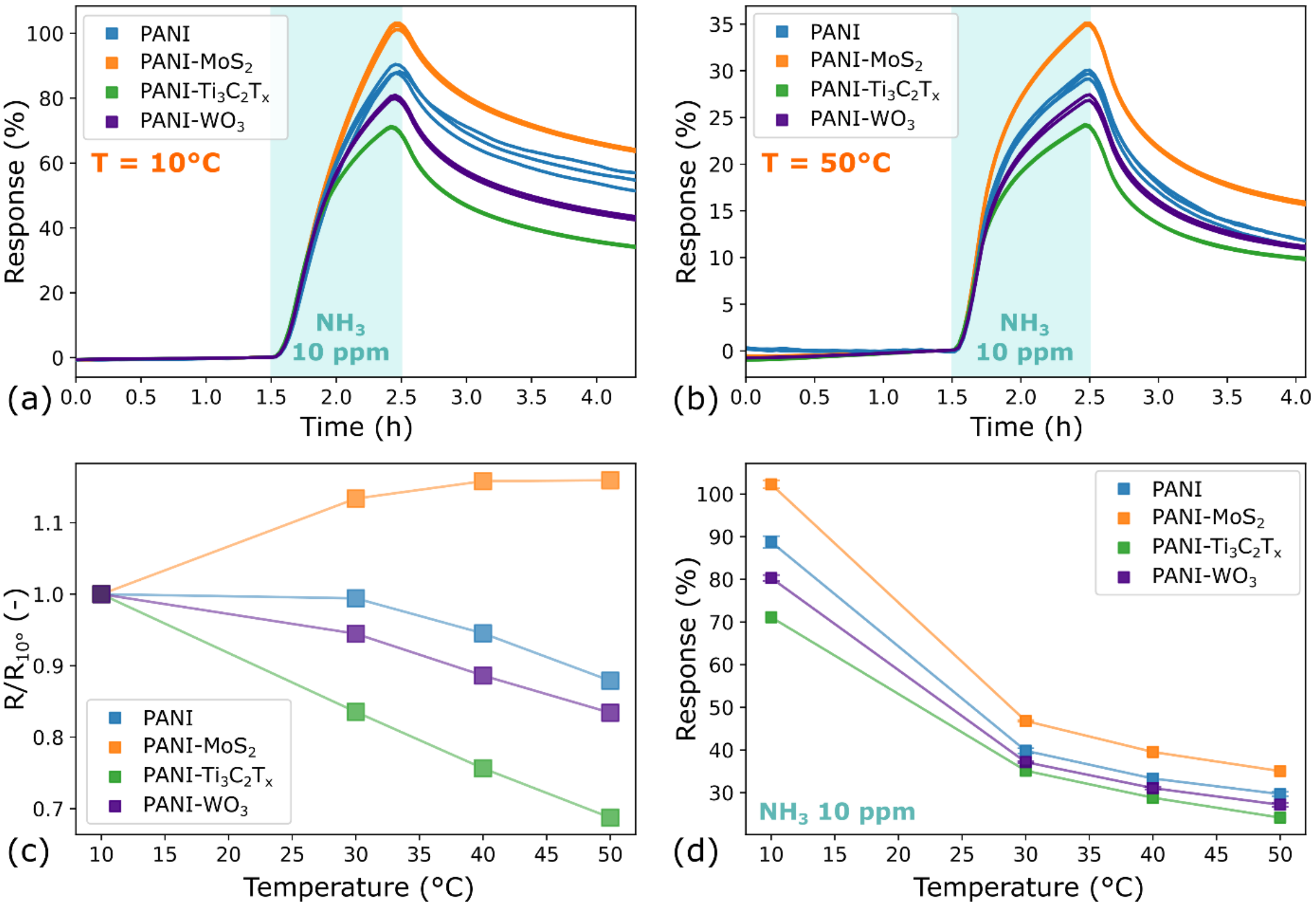

***Figure S4: Effect of temperature on $NH_3$ sensing with PANI-based materials.*** *(a), (b), Response of PANI, PANI-$MoS_2$, PANI-$Ti_3C_2T_x$ and PANI-$WO_3$ to 10 ppm $NH_3$ at 10 and 50 °C in dry air, respectively. The response of three sensing pixels for each material measured simultaneously is depicted. (c) Baseline resistance variation $R/R_{10°}$ of the PANI-based materials as a function of temperature in dry air, where $R_{10°}$ is defined as the resistance measured at 10 °C. (d) Response of PANI-based materials to 10 ppm $NH_3$ as a function of temperature, in dry air.*

Here, we focus on the effect of temperature on PANI-based materials, by first studying their baseline resistance dependence with temperature, which is depicted in Figure S4 (c). Here, PANI, PANI-$Ti_3C_2T_x$ and PANI-$WO_3$ show a negative $d\rho/dT$ while PANI-$MoS_2$ displays the opposite trend. This inversion indicates a transition from hopping-dominated transport in PANI to a metallic-like transport regime in the PANI-$MoS_2$ composite [1]. Several studies report that PANI-$MoS_2$ exhibits significantly lower electrical resistivity than pure PANI or pure $MoS_2$, which is attributed to the improved compactness of PANI when combined with $MoS_2$, and strong interfacial electronic coupling and charge-transfer interactions between PANI and $MoS_2$ facilitating charge transport and reducing percolation barriers in the sensing layer [2-4]. It is important to point out that the switch to a different conduction regime does not always happen for PANI- $MoS_2$. As an example, the protocol used here is very similar to the one reported in the work of Tian and coworkers, which reports an increase in the electrical resistivity of the composite compared to the pristine materials [5]. They attribute the increase in resistivity to the differences in work function of both materials, creating potential barriers due to the band bending at the interfaces between PANI and $MoS_2$. As $MoS_2$ is prepared differently here, its work function is possibly closer to the one of PANI, avoiding the creation of potential barriers at the interfaces.

The response curves of all materials are shown at 10°C and at 50°C in Figures S4 (a) and (b) respectively. Increasing the temperature accelerates the sensing response but significantly reduces its amplitude, for all materials. The measurements shown here have been acquired in dry air and are therefore consistent with the results presented above, where a partial recovery is observed after a sensing response that does not reach saturation. Here, PANI- $MoS_2$ dominates the response for each temperature considered, as depicted in Figure S4 (d), which can be explained by its higher response in dry conditions and the aging process that decreases the sensing response of each material differently, as explained later. Going back to temperature dependence, all the materials follow the same trend for which the response amplitude decreases as temperature increases, despite not having the same baseline resistance dependence on temperature.

## S3 PANI-based composites on paper substrates

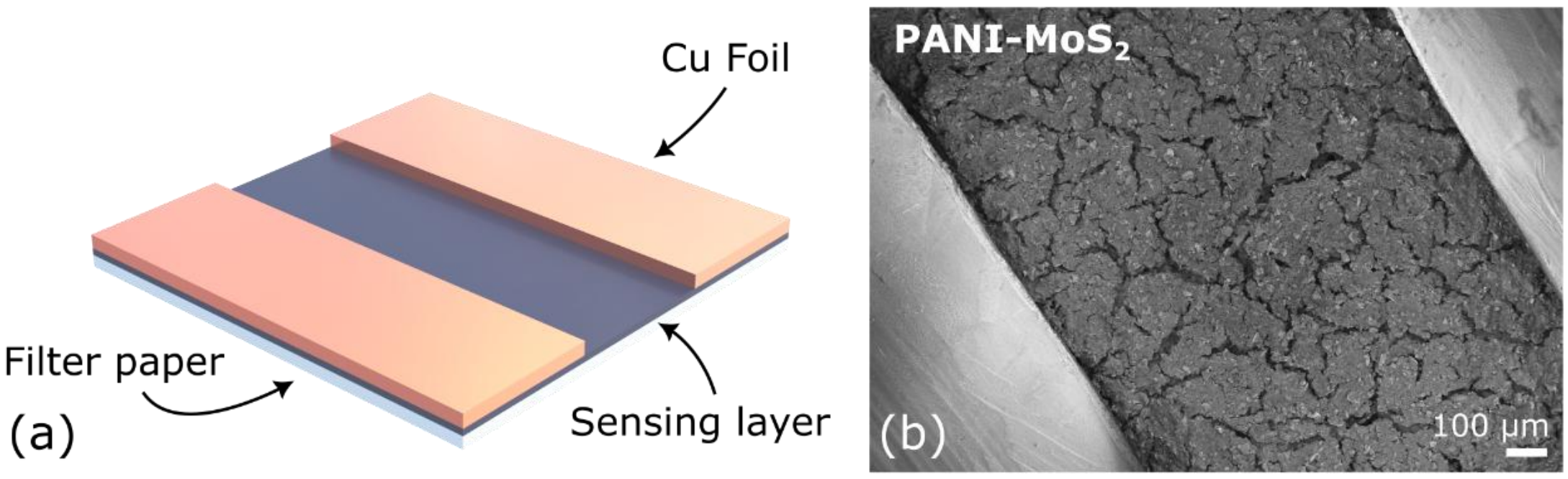

***Figure S5: Chemiresistor on paper substrate: an illustration.*** *(a) Illustration of the layers of the paper-substrate chemiresistor. Note that the filter paper is usually filled with the sensing layer rather than having two separate layers. (b) SEM image of paper-based chemiresistor with a PANI-$MoS_2$ sensing layer.*

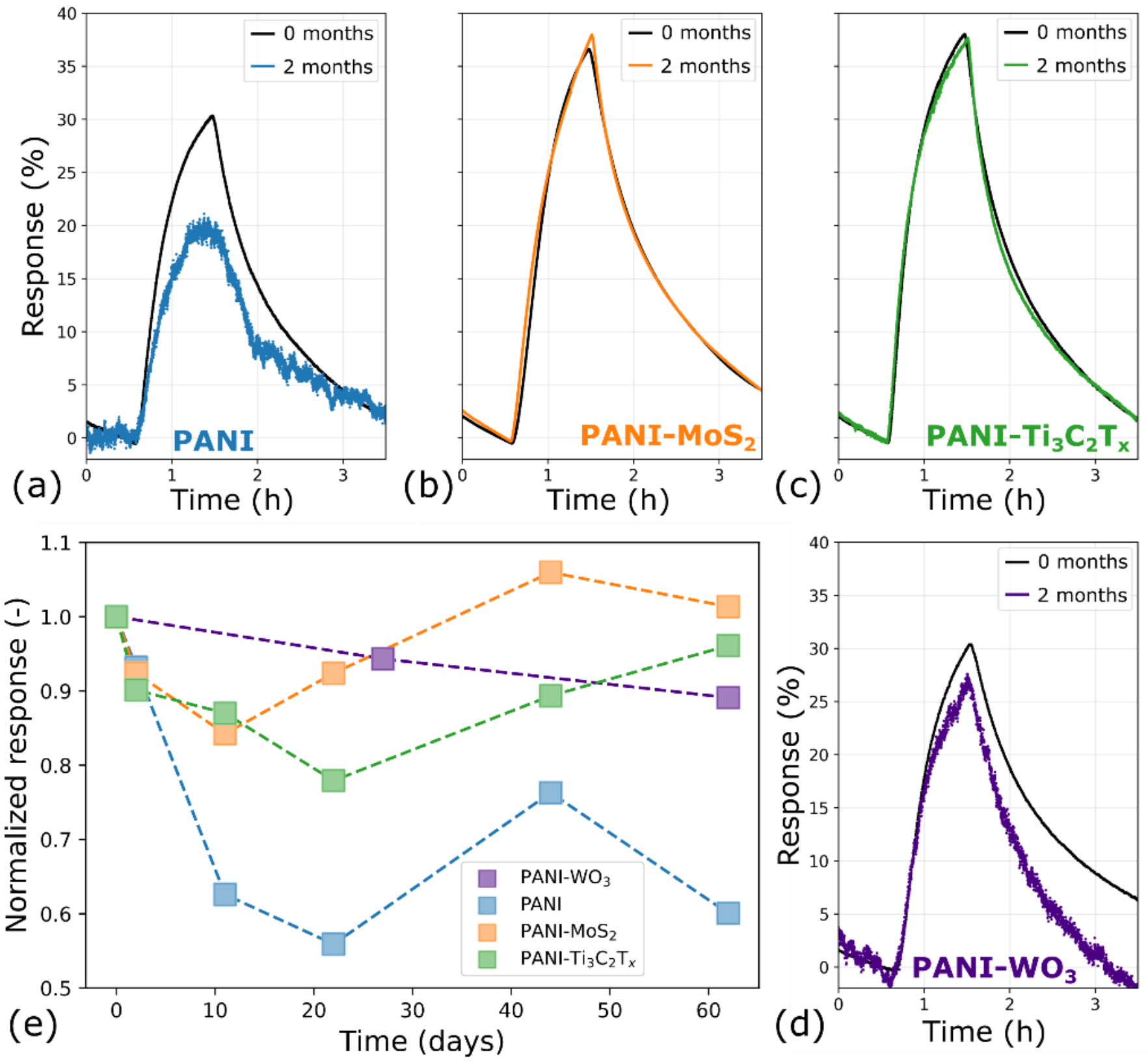

***Figure S6: Aging of the sensing performances of PANI-based sensing materials on paper substrate.*** *(a-d) Response of PANI, PANI-$MOS_2$, PANI-$Ti_3C_2T_x$ and PANI-$WO_3$ on paper substrate to 5 ppm $NH_3$: initial response curve is depicted in black, and response after two months in the same conditions is colored. The responses were acquired at 50 % RH and 20 °C. (e) Evolution of the response of paper sensors to 5 ppm $NH_3$ in the same conditions, as a function of time. The responses are normalized by their value at $t = 0$ for better visualization.*

The response of paper sensors to 5 ppm ammonia has been recorded over two months, as shown in Figure S6. The response of each material is shown before and after two months in Figure S6 (a-d), where a striking difference can be observed between PANI and the other composites. Besides a reduced response amplitude, PANI exhibits a much noisier signal and slower kinetics than its initial signal. PANI-$WO_3$ exhibits a similar but less marked effect on the response characteristic after two months. On the contrary, the responses of PANI-$MoS_2$ and PANI-$Ti_3C_2T_x$ to 5 ppm $NH_3$ are nearly identical to their initial response curve at $t = 0$, which is a very encouraging feature for further applications with PANI-2D composites and paper substrates.

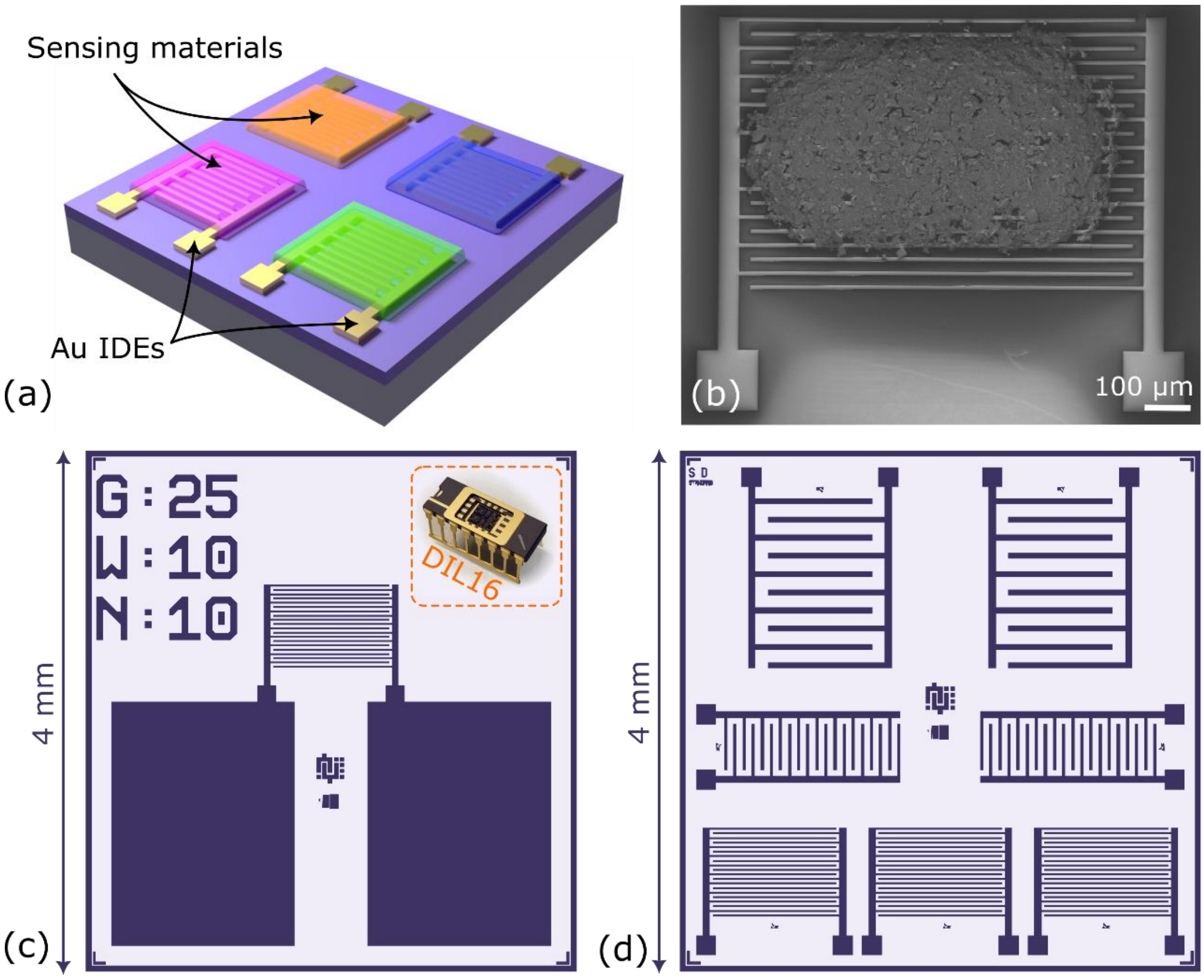

*Figure S7: **Chemirestistors: an illustration and electrode design.** (a) Illustration of a multi-pixel chemiresistor with 4 different sensing pixels. (b) SEM image PANI-$MoS_2$ deposited on a pair of IDEs (25 µm gap and 10 µm digit width). (c) Single electrode design, where G, W and N correspond to the gap between two digits, their width and the number of digits, respectively. (d) 7-pixel electrode design that includes two electrodes of 100 µm gap, 50 µm gap and three electrodes 25 µm gap.*

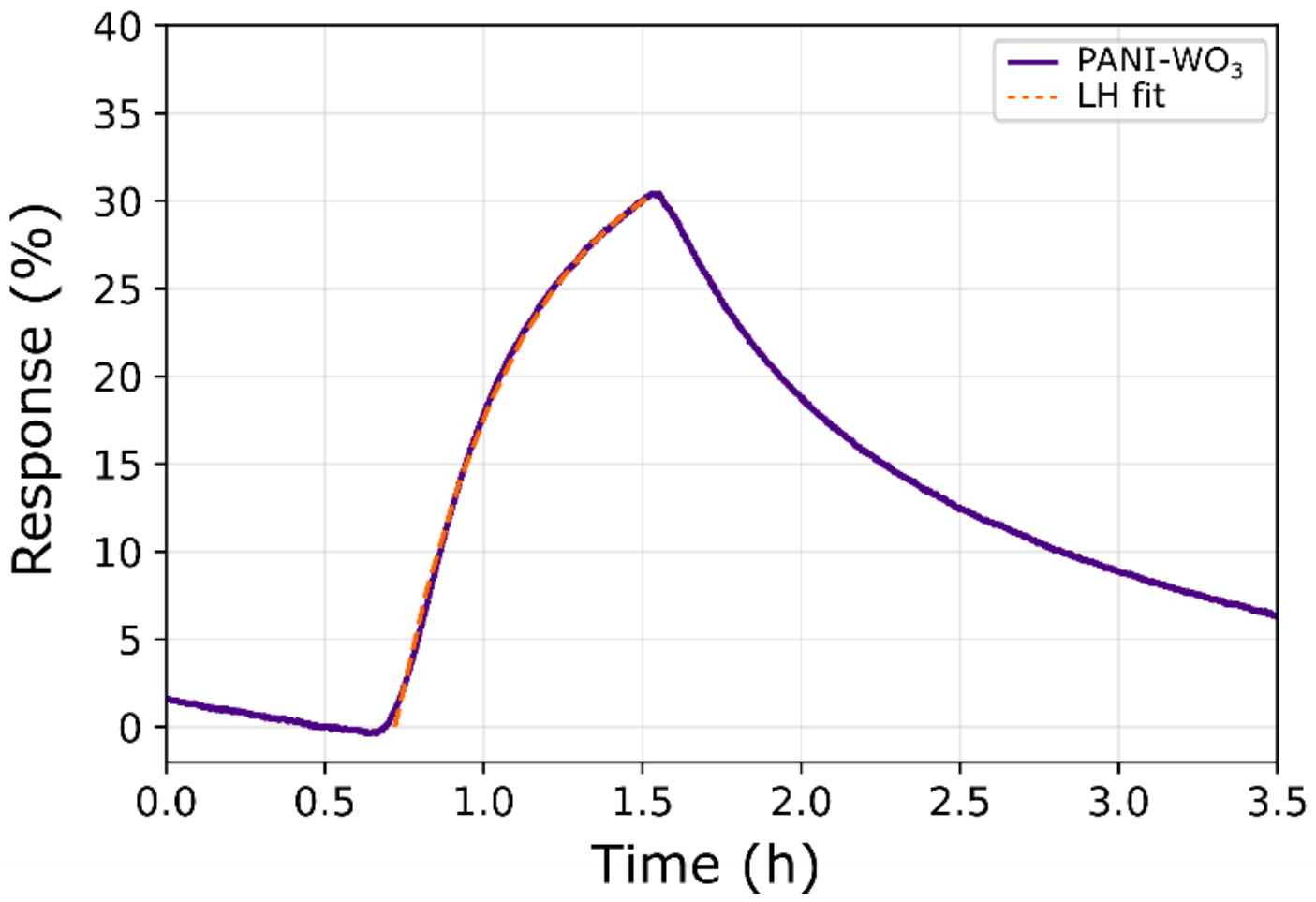

*Figure S8: Response of PANI-$WO_3$ to 5 ppm NH3, fitted with the Langmuir–Hinshelwood mechanism, defined as $S(t) = S_\infty(1 - e^{-\frac{t}{\tau_a}})$, where $S_\infty$ is the maximal response obtained when saturation is reached and $\tau_a$ is the characteristic response time related to the initial gas concentration and surface reaction rate constant.*

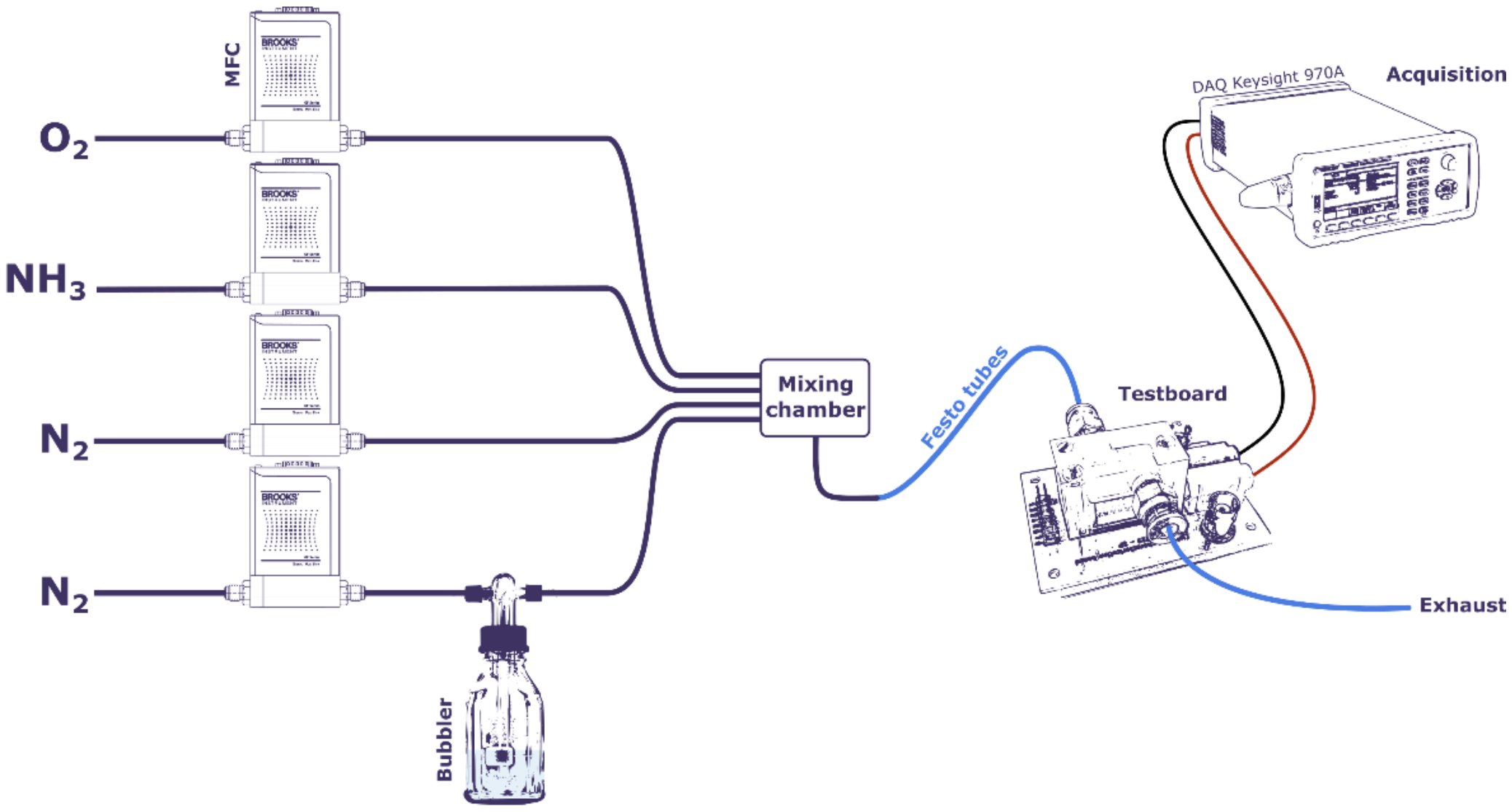

*Figure S9: Illustration of the gas setup used for this work.*